\documentclass[aps,prb,reprint,nofootinbib,nobalancelastpage,amsmath,amssymb,superscriptaddress,longbibliography]{revtex4-2}
\usepackage{graphicx}
\usepackage[hidelinks]{hyperref}
\hypersetup{pdfauthor={Hao Tan, Qimin Zhang, Yinsheng Liao},pdftitle={Sharp high-dimensional threshold in the product-weighted Knabe spectral-gap criterion}}
\newcommand{\ee}{\mathrm{e}}
\newcommand{\Z}{\mathbb Z}

\newcommand{\sech}{\operatorname{sech}}
\newtheorem{theorem}{Theorem}
\begin{document}
\title{Sharp high-dimensional threshold\\
in the product-weighted Knabe spectral-gap criterion}
\author{Hao Tan}
\email[Contact author: ]{tanhao4869@gmail.com}
\affiliation{The Hong Kong University of Science and Technology (Guangzhou), Guangzhou, China}
\author{Qimin Zhang}
\affiliation{The Hong Kong Polytechnic University, Hong Kong, China}
\author{Yinsheng Liao}
\affiliation{Nanyang Technological University, Singapore, Singapore}

\begin{abstract}
For a frustration-free nearest-neighbor projector Hamiltonian on a
$D$-dimensional torus, a Knabe criterion bounds the global gap in terms of
the gap on an open box of side $\ell$. For the parabolic weights of Lemm
and Xiang, the coefficient of $\ell^{-2}$ in the large-box threshold is
$5(6/5)^D$. We construct discrete Helmholtz weights that reduce this
exponential dependence to $(\ee/2)D+o(D)$ as $D\to\infty$.
For each fixed $D\ge2$, the large-box lower limit of the optimized
coefficient is at least $(D+1)^{D+1}/(2D^D)$, so the leading constant
$\ee/2$ is optimal among admissible product weights.
Our gap prefactor is at least $\ee^{-5/4}$ for $\ell\ge4(D+5)$ and tends to
$\ee^{-1}$ when we take $\ell\to\infty$ before $D\to\infty$.
Explicit trials improve on the parabolic coefficient at
every fixed $D\ge2$. In a spin-$1/2$ model, the Helmholtz weights certify
positive torus gaps from an $11\times11$ square and a $7^3$ cube.
With the Lemm--Xiang bond weights fixed, the optimal site interpolation
gives a threshold above the local gap on each box.
We prove the weight estimates and the resulting gap criterion in Lean~4.
\end{abstract}
\maketitle
\begingroup
\renewcommand{\thefootnote}{}
\footnotetext[0]{Coauthor emails (Qimin Zhang, Yinsheng Liao):\\
  \href{mailto:qi-min.zhang@connect.polyu.hk}{qi-min.zhang@connect.polyu.hk},
  \href{mailto:liaoyinshengsg@gmail.com}{liaoyinshengsg@gmail.com}}
\endgroup
\raggedbottom

\section{Introduction}\label{sec:intro}
In a translation-invariant frustration-free spin system, a lower bound on the
spectral gap of one open box can certify a gap on arbitrarily large tori.
For a sum of local projections, Knabe's comparison of the squared Hamiltonian
with a sum of squares on translated boxes gives the threshold that the
local gap must exceed~\cite{knabe1988energy,tasaki2020affleck}. The margin above this threshold
determines how accurately one needs to estimate the box gap.

Spatial weights reduce the threshold by suppressing terms near the boundary
of a box~\cite{gosset2016local}. For a frustration-free chain with gap $\gamma$,
Anshu, Arad, and Vidick showed that coarse graining on a length scale
$O(\gamma^{-1/2})$ yields a gap of order one~\cite{anshu2016simple}.
Anshu used coarse graining to derive inverse-square thresholds on
finite-dimensional lattices~\cite{anshu2020improved}. Lemm and Lucia related the inverse-square
scale to critical finite-size gaps on more general interaction graphs~\cite{lemm2025critical}.

For Euclidean boxes in $D\ge3$, Lemm obtained the dimension-independent
threshold $\ell^{-1}+2\ell^{-2}$~\cite{lemm2020finite}. The product weights of
Lemm and Xiang give a threshold of order $\ell^{-2}$ with large-box coefficient
$5(6/5)^D$~\cite{lemm2022quantitatively}. Their Remark~2.4(iii) asks whether the coefficient of
$\ell^{-2}$ can be independent of dimension.

We study this question within the admissible product class of Ref.~\cite{lemm2022quantitatively},
in which the weight of a bond has one longitudinal factor and $D-1$
transverse factors. The transverse normalization favors a nearly constant
profile, whereas the longitudinal Dirichlet energy penalizes a sharp drop
to zero at either end of the box.
We show that these competing requirements force the optimal large-box
threshold coefficient to grow linearly in $D$, with leading constant $\ee/2$.

\begin{figure}[b]
\centering
\includegraphics[width=\columnwidth]{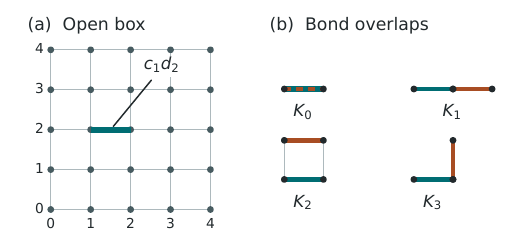}
\caption{Product weights on a square slice. (a) At $\ell=4$, the marked
bond from $(1,2)$ to $(2,2)$ takes $c_1$ from the four bond positions
along a row and $d_2$ from the five rows.
(b) Each coefficient sums the weight product of the indicated pair over
box translations. The bonds coincide for $K_0$, are collinear neighbors
for $K_1$, lie one row apart for $K_2$, and meet at a right angle for $K_3$.}
\label{fig:geometry}
\end{figure}

Along each axis the box has $\ell$ bonds and $\ell+1$ sites, so the two
weight profiles live on different meshes [Fig.~\ref{fig:geometry}(a)].
We obtain the transverse site
weights by averaging adjacent longitudinal bond weights and adding a
constant. We choose the largest shift satisfying $\max(K_1,K_2)\le K_3$,
where $K_1$ and $K_2$ come from parallel bonds and $K_3$ from perpendicular
bonds [Fig.~\ref{fig:geometry}(b)]. For our Helmholtz weights this
gives a gap prefactor bounded below uniformly in $D$ when $\ell\ge4(D+5)$.

\section{Model and main results}\label{sec:model}
\subsection{The product-weighted criterion}
Let $D\ge2$, $L\ge3$, and $1\le\ell<L/2$. On
$\mathbb T_L^D=(\Z/L\Z)^D$ take one positively oriented edge $e$ per
site and coordinate direction. The Hamiltonian $H=\sum_e h_e$ acts on a
finite-dimensional complex spin space, where the $h_e$ are Hermitian
projections with a common zero-energy state. Terms on disjoint edges commute.
For each open box $B_t=t+\{0,\ldots,\ell\}^D$, let $H_t=\sum_{e\in B_t}h_e$,
where the sum runs over its internal nearest-neighbor bonds. We take
$\gamma_\ell>0$ to be a common lower bound on the positive eigenvalues
of the $H_t$, so that for a translation-invariant system it suffices to
check one box. Write $\gamma_L^{\rm per}$ for the smallest positive
eigenvalue of $H$ when one exists.

Take positive sequences $c=(c_0,\ldots,c_{\ell-1})$ and
$d=(d_0,\ldots,d_\ell)$. Both are invariant under reversal and
nondecreasing up to the midpoint. In local box coordinates the edge
$(x,x+\hat{\jmath})$ carries weight
$c_{x_j}\prod_{k\ne j}d_{x_k}$.

For $u=c,d$ define the one-dimensional sums
\[
\begin{aligned}
 S_u&=\sum_i u_i, & Q_u&=\sum_i u_i^2,\\
 A_u&=\sum_i u_i u_{i+1}, & P&=\sum_{j=0}^{\ell-1}c_jd_j .
\end{aligned}
\]
All indices lie in the domains of the weights. Put $n=\ell+1$.
Summing the weight products of the pairs in Fig.~\ref{fig:geometry} over box translations gives
\begin{subequations}\label{eq:ks}
\begin{gather}
 K_0=Q_c Q_d^{D-1},\qquad K_1=A_c Q_d^{D-1},\\
 K_2=Q_c A_d Q_d^{D-2},\qquad K_3=P^2 Q_d^{D-2}.
\end{gather}
For perpendicular bonds, either endpoint gives the same factor in $K_3$.
Indeed, reversing both weights via $j\mapsto\ell-1-j$ gives
$\sum_{j=0}^{\ell-1}c_jd_{j+1}=P$. The mean weight determines a fifth coefficient,
\begin{equation}
 K_4=\frac{S_c^2S_d^{2(D-1)}}{\ell n^{D-1}} .
\end{equation}
\end{subequations}
A pair $(c,d)$ is admissible if it has the stated shape and
$\max(K_1,K_2)\le K_3$. For such weights the criterion of Lemm and
Xiang [Proposition~3.1 of Ref.~\cite{lemm2022quantitatively}] reads
\begin{equation}\label{eq:criterion}
 \gamma_L^{\rm per}\ge p_\ell(\gamma_\ell-t_\ell),
\end{equation}
with prefactor and threshold
\begin{equation}\label{eq:threshold}
 p_\ell=\frac{K_4}{K_3},\qquad t_\ell=\frac{K_0+K_3-2K_1}{K_4}.
\end{equation}

\subsection{The optimal coefficient}
At each box length we optimize over the admissible class and set
\begin{equation}
 b_{D,\ell}=\inf_{(c,d)\ {\rm admissible}}\ell^2t_\ell(c,d).
                                                                    \label{eq:opt}
\end{equation}
In Eq.~\eqref{eq:opt} we set $\inf\varnothing=+\infty$. At fixed $D$ the
construction in Sec.~\ref{sec:upper} gives admissible weights for all large
$\ell$. Write $b_D^-=\liminf_{\ell\to\infty} b_{D,\ell}$ and
$b_D^+=\limsup_{\ell\to\infty} b_{D,\ell}$.

\begin{theorem}[High-dimensional optimum]\label{thm:main}\hspace{0pt}\par\nopagebreak
For every $D\ge2$, the optimized coefficients obey
\begin{equation}\label{eq:squeeze}
 L_D\le b_D^-\le b_D^+\le U_D .
\end{equation}
The bounding coefficients are
\begin{equation}\label{eq:bounds}
 L_D=\frac{(D+1)^{D+1}}{2D^D},\qquad
 U_D=\frac{\ee}{2}\frac{(D+5)^3}{(D+3)^2}.
\end{equation}
Moreover, $b_D^+<5(6/5)^D$ at each such $D$, and
\begin{equation}
 \lim_{D\to\infty}\frac{b_D^-}{D}
 =\lim_{D\to\infty}\frac{b_D^+}{D}=\frac{\ee}{2}.           \label{eq:main}
\end{equation}
\end{theorem}

\begin{figure*}[t]
\centering
\includegraphics[width=.94\textwidth]{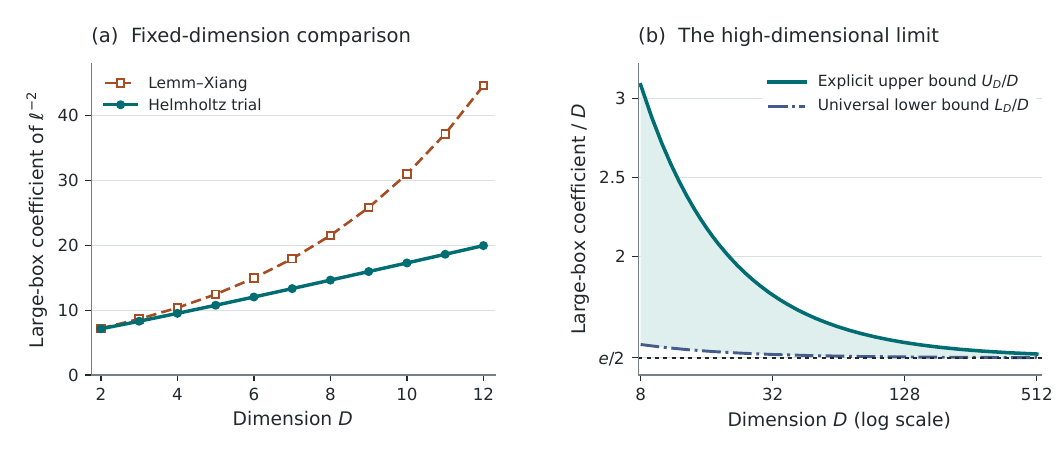}
\caption{Threshold coefficients after the large-box limit.
(a) The parabolic value $5(6/5)^D$ from Ref.~\cite{lemm2022quantitatively} and the
Helmholtz trial value $\Phi_D(a)$ from Eq.~\eqref{eq:phi}. We use
$a=1.606$ for $D=2$, $a=2.32$ for $D=3$, and $a=(D+2)/2$ for the other
displayed dimensions. Lines connect integer dimensions.
(b) The bounds in Eq.~\eqref{eq:bounds}, divided by $D$. The shaded interval
contains both $b_D^-/D$ and $b_D^+/D$. The dotted line marks $\ee/2$.}
\label{fig:dimension}
\end{figure*}

The order of the limits is part of Eq.~\eqref{eq:main}. In particular,
$L_D/D=(1+1/D)^{D+1}/2>\ee/2$ at fixed $D$. A dimension-independent
coefficient of $\ell^{-2}$ is therefore impossible in this product class.
Figure~\ref{fig:dimension}(a) compares Helmholtz trials with the parabolic
value $5(6/5)^D$ for $2\le D\le12$. A single trial parameter, $a=1.606$,
suffices to prove the strict inequality for every $D\ge2$
(Sec.~\ref{sec:largebox}).
The bounds $L_D$ and $U_D$ fix the high-dimensional slope $\ee/2$
[Fig.~\ref{fig:dimension}(b)].

\begin{theorem}[Finite-box criterion]\label{thm:box}\hspace{0pt}\par\nopagebreak
Set $K=D+5$ and assume $\ell\ge4K$. The weights constructed in
Sec.~\ref{sec:shift} satisfy
$\max(K_1,K_2)=K_3$ and
\begin{subequations}
\begin{gather}
 t_\ell\le T_{D,\ell}:=
 \frac{U_D}{\ell^2}\left(1+\frac{18K}{\ell}\right)
 \ee^{(D-1)/\ell},                                         \label{eq:finite}\\
 p_\ell\ge \ee^{-1-(D-1)/\ell}\ge\ee^{-5/4}.              \label{eq:uniformp}
\end{gather}
\end{subequations}
If $\gamma_\ell>T_{D,\ell}$, the global gap is at least
$\ee^{-1-(D-1)/\ell}(\gamma_\ell-T_{D,\ell})$.
For these weights $\lim_{D\to\infty}\lim_{\ell\to\infty}p_\ell=\ee^{-1}$.
\end{theorem}

For the lower bound in Eq.~\eqref{eq:squeeze}, the longitudinal energy
$Q_c-A_c$ constrains the mean of $c$ and hence every transverse factor.
For the upper bound we choose a discrete Helmholtz profile whose transverse
cost is of order $1/D$ per factor.

\subsection{Operator comparison}
Let $B_t^w$ denote the weighted sum of the projections in box $B_t$.
The common local gap bounds $\sum_t(B_t^w)^2$ below by $\gamma_\ell K_4 H$.
To bound it from above we compare it with $K_3 H^2$, since a pair of
perpendicular bonds sharing a site already has coefficient $K_3$ in the
sum of squares. For disjoint bonds we can raise the coefficient to $K_3$
because the product of two commuting projections is positive.

The anticommutator of consecutive collinear bonds can have either sign,
so these pairs require a separate estimate. For projections
$h_e,h_f$, positivity of $(h_e+h_f)^2$ gives
$\{h_e,h_f\}\ge-h_e-h_f$. Each bond has two collinear neighbors,
which accounts for the factor of two in the correction $2(K_3-K_1)H$.
Adding the diagonal correction $(K_0-K_3)H$ gives the threshold numerator
in Eq.~\eqref{eq:threshold}. Appendix~\ref{app:operator} gives the quadratic-form proof.

\section{A lower bound for admissible product weights}\label{sec:lower}
Only the collinear constraint $K_1\le K_3$ enters the lower bound.
Set $E=Q_c-A_c$. Zero extension at $-1$ and $\ell$ gives
$2E=\sum_{i=0}^{\ell}(c_i-c_{i-1})^2$. Normalize the energy and the
two means by
\begin{equation}
 \delta=\frac{E}{Q_c},\qquad X=\frac{S_c^2}{nQ_c},\qquad
 Y=\frac{S_d^2}{nQ_d}.                                      \label{eq:xy}
\end{equation}
Counting the padded zero in $c$ gives both means $n$ entries.
We use the variance $1-X$ to bound $\delta$ from below and the collinear
constraint to limit how far $Y$ can exceed $X$ in the resulting lower
bound on $t_\ell$.
\begin{subequations}
\begin{gather}
 1\le 2n^2\delta(1-X),                                      \label{eq:sob}\\
 Y\le X+2\sqrt{\delta},                                      \label{eq:angle}\\
 t_\ell\, X Y^{D-1}\ge \frac{\ell}{n}\,\delta.               \label{eq:normalized}
\end{gather}
\end{subequations}
To obtain Eq.~\eqref{eq:sob}, we use the discrete interpolation bound
\begin{equation}
 Q_c^2\le 2n E(nQ_c-S_c^2).                                 \label{eq:interp}
\end{equation}
Appendix~\ref{app:interp} derives it from the periodic interpolation
inequality of Ilyin \emph{et al.}~\cite{ilyin2016one}. The formal proof also gives
a direct discrete derivation using the Dirichlet resolvent.

For Eq.~\eqref{eq:angle}, append a zero to $c$ and write $u,v$ for the
unit vectors in the directions of the extended $c$ and of $d$. Let
$w=n^{-1/2}(1,\ldots,1)$ and $\rho=\langle u,v\rangle$. Admissibility
gives $\rho^2=P^2/(Q_cQ_d)\ge1-\delta$. Since the component of $v$
orthogonal to $u$ has norm $\sqrt{1-\rho^2}$, we have
\[
 \sqrt Y=\langle v,w\rangle\le\rho\sqrt X+\sqrt{1-\rho^2}.
\]
Both normalized means lie in $[0,1]$. Factoring $Y-X$ and using
$\sqrt Y+\sqrt X\le2$ gives
Eq.~\eqref{eq:angle}. Finally, $K_0+K_3-2K_1\ge K_0-K_1=\delta K_0$ and
$K_4/K_0=(n/\ell)XY^{D-1}$ give Eq.~\eqref{eq:normalized}.

Eliminating $\delta$ between Eqs.~\eqref{eq:sob} and~\eqref{eq:normalized} gives
\[
 2\ell^2t_\ell(1-X)X Y^{D-1}\ge(\ell/n)^3 .
\]
When $Y=X$, the product $(1-X)X^D$ has its maximum $1/(2L_D)$ at
$X=D/(D+1)$. To allow for $Y>X$ at finite $\ell$, set
$\eta=2\sqrt{L_D}/n$. If $n^2\delta\ge L_D$, Eq.~\eqref{eq:normalized}
and $X,Y\le1$ give $\ell^2t_\ell\ge(\ell/n)^3L_D$.
Otherwise Eq.~\eqref{eq:angle} gives $Y\le X+\eta$.
The arithmetic--geometric mean inequality for $D(1-X)$ and
$D$ copies of $X+\eta$ gives
\begin{equation}
 D(1-X)X Y^{D-1}
 \le \left[\frac{D}{D+1}(1+\eta)\right]^{D+1}.               \label{eq:amgm}
\end{equation}
In either case,
\begin{equation}
 \ell^2 t_\ell\ge
 \left(\frac{\ell}{n}\right)^3
 \frac{L_D}{(1+2\sqrt{L_D}/n)^{D+1}}.                         \label{eq:lowerfinite}
\end{equation}
The right side of Eq.~\eqref{eq:lowerfinite} is independent of the weights.
Taking the infimum at each $\ell$ and then the lower limit at fixed $D$
gives $b_D^-\ge L_D$.

\section{Helmholtz weights and the matching upper bound}\label{sec:upper}
\begin{figure*}[t]
\centering
\includegraphics[width=.97\textwidth]{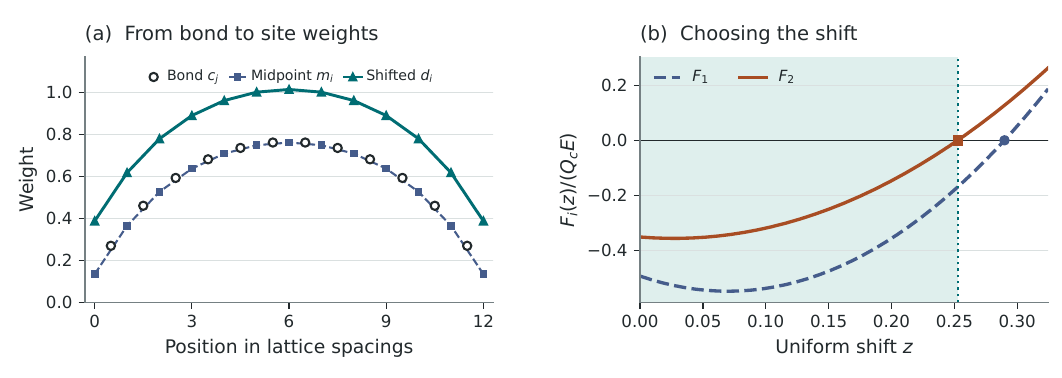}
\caption{Construction of the site weights for $\ell=12$ and $a=K/2=2.32$.
(a) Open circles lie at bond centers. Squares and triangles give the site
weights before and after the shift. (b) Both quadratics are nonpositive
in the shaded interval. The square and circle mark their positive zeros. The dotted line marks the smaller root $\beta$. Here $F_2$ sets the shift.}
\label{fig:construction}
\end{figure*}

\subsection{Bond weights and the transverse shift}\label{sec:shift}
We seek a profile that stays nearly flat in the interior to limit the
transverse normalization cost and approaches zero gradually at the ends
to control the longitudinal Dirichlet energy. We therefore minimize
\mbox{$2E+\mu\sum_{j=0}^{\ell-1}(1-c_j)^2$} with $c_{-1}=c_\ell=0$.
For $K>0$, writing $r=\ell/(\ell+K)$ and $\mu=(1-r)^2/r$ gives the minimizer
\begin{equation}\label{eq:helm}
 c_j=1-\frac{r^{j+1}+r^{\ell-j}}{1+r^{\ell+1}},\qquad 0\le j<\ell .
\end{equation}
Stationarity at site $j$ gives the forced Dirichlet equation
\begin{equation}\label{eq:force}
 2c_j-c_{j-1}-c_{j+1}=\mu(1-c_j).
\end{equation}
In Eq.~\eqref{eq:helm} each boundary contributes a term to $1-c_j$
that decays into the interior over $1/\log(1+K/\ell)$ lattice spacings.
For $K=D+5$ and $\ell\ge4K$, this length is of order $\ell/D$.
Factoring the numerator as $(1-r^{j+1})(1-r^{\ell-j})$ shows that
$c$ is positive and symmetric, and the sign of its forward difference
is the sign of $r^{j+1}-r^{\ell-j-1}$.
Multiplying Eq.~\eqref{eq:force} by $c_j$ and summing gives the exact
energy $2E=\mu(S_c-Q_c)$.

At site $i$ the adjacent bond weights have mean $m_i=(c_{i-1}+c_i)/2$,
with $c_{-1}=c_\ell=0$ at the boundary. To reduce the extra $E/2$ that
this average contributes to the longitudinal factor in the threshold
[Eq.~\eqref{eq:factor}], we shift all site weights by the same amount,
\begin{equation}\label{eq:shift}
 d_i(z)=m_i+z,\qquad z\ge0 .
\end{equation}
Figure~\ref{fig:construction}(a) shows the site weights before and after
the shift at $\ell=12$. Since both operations preserve symmetry and
unimodality, only the two overlap constraints restrict $z$.
Write $S=S_c$, $Q=Q_c$, $A=A_c$, and $P(z)=\sum_j c_jd_j(z)$.
At zero shift we have $P(0)=Q_m=M$, where $M=(Q+A)/2=Q-E/2$.
Expanding the sums in $z$ gives
\begin{subequations}\label{eq:shiftmom}
\begin{gather}
 S_{d(z)}=S+nz,\qquad P(z)=M+Sz, \\
 Q_{d(z)}=M+2Sz+nz^2, \\
 A_{d(z)}=A_m+(2S-c_0)z+\ell z^2.
\end{gather}
\end{subequations}
With $m_{-1}=m_{\ell+1}=0$, the Dirichlet energy of $m$ is
$M-A_m=\tfrac12\sum_{i=0}^{\ell+1}(m_i-m_{i-1})^2$.
By Eq.~\eqref{eq:midenergy}, midpoint averaging lowers the energy by
$W/8=E-(M-A_m)=O(\ell^{-2})$ at fixed $K$.
The overlap constraints require $F_1(z)=A Q_{d(z)}-P(z)^2\le0$ and
$F_2(z)=Q A_{d(z)}-P(z)^2\le0$. Substituting Eq.~\eqref{eq:shiftmom} gives
\begin{subequations}
\begin{equation}\label{eq:f1}
 F_1(z)=(nA-S^2)z^2-ESz-ME/2 ,
\end{equation}
\begin{equation}\label{eq:f2}
\begin{split}
 F_2(z)={}&(\ell Q-S^2)z^2+(ES-Qc_0)z\\
          &+Q(W/8-E/2)-E^2/4 .
\end{split}
\end{equation}
\end{subequations}
If both leading coefficients are positive and both constant terms are
negative, each $F_i$ has a unique positive root $\beta_i$.
The admissible shifts then form the interval $[0,\min(\beta_1,\beta_2)]$.
We choose its right endpoint, $\beta=\min(\beta_1,\beta_2)$, so that
the weights $d=d(\beta)$ from Eq.~\eqref{eq:shift} satisfy
$K_3=\max(K_1,K_2)$. In Fig.~\ref{fig:construction}(b) the shift is set by $F_2$.

For any site weights $d$, the threshold factors as
\begin{equation}
 t_\ell=
 \frac{\ell}{S^2}\left(E+\frac{P^2}{Q_d}-A\right)
 \left(\frac{nQ_d}{S_d^2}\right)^{D-1}.                      \label{eq:factor}
\end{equation}
At $z=0$ we have $P(0)=Q_m=M$, so the longitudinal term is
$E+M-A=3E/2$. At $z=\beta$ this term drops
to $E$ if $F_1(\beta)=0$. If $F_2$ reaches zero first, the excess
over $E$ is $-F_1(\beta)/Q_d$.

\begin{figure*}[t]
\centering
\includegraphics[width=.94\textwidth]{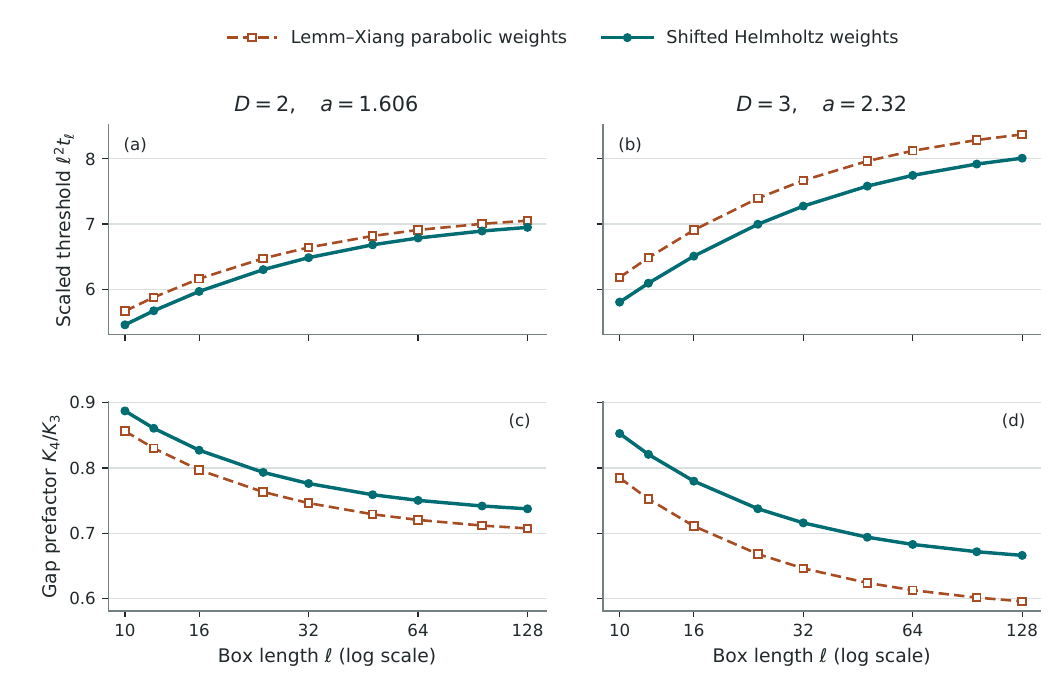}
\caption{Finite-box comparison of two explicit weight choices. Panels
(a) and (b) give the scaled threshold, and panels (c) and (d) give the
gap prefactor. We use the parabolic weights of Eq.~\eqref{eq:lxweights}
and the shifted Helmholtz weights of Sec.~\ref{sec:shift} with $K=2a$.
Markers give evaluations of Eqs.~\eqref{eq:ks}
at nine integer box lengths per dimension. Lines join the sampled
values.}
\label{fig:boxes}
\end{figure*}

\subsection{A bound at finite box length}
Take $K=D+5$ and $\ell\ge4K$. Appendix~\ref{app:moments} gives
\begin{subequations}\label{eq:finscalar}
\begin{gather}
 S\ge\ell(1-2/K),\qquad E\le K/(2\ell),\\
 \ell Q/S^2\le R,\qquad R=1+1/K .
\end{gather}
\end{subequations}
Appendix~\ref{app:excess} proves that both positive roots exist in this range and that
\begin{equation}
 0\le P^2/Q_d-A\le 18(K/\ell)E.                             \label{eq:excess}
\end{equation}
The shift also improves the transverse mean. At zero shift,
$S_m^2/Q_m=S^2/M\ge S^2/Q$. The derivative of
$(S+nz)^2/(M+2Sz+nz^2)$ has the sign of $nM-S^2\ge0$.
Consequently,
\begin{equation}
 \frac{nQ_d}{S_d^2}\le (1+1/\ell)R.                         \label{eq:transmean}
\end{equation}
Inserting the moment and excess bounds into
Eq.~\eqref{eq:factor} and using $R^{D-1}\le\ee$ proves
Eq.~\eqref{eq:finite}. For the prefactor, Cauchy--Schwarz gives
$K_3\le K_0$. Hence
\[
p_\ell\ge\frac{K_4}{K_0}
 \ge R^{-D}(1+1/\ell)^{-(D-1)}
 \ge\ee^{-1-(D-1)/\ell}.
\]
This proves the finite-box bounds of Theorem~\ref{thm:box}. At fixed $D$,
Eq.~\eqref{eq:finite} yields $b_D^+\le U_D$. Dividing
Eq.~\eqref{eq:squeeze} by $D$ and taking $D\to\infty$ proves
Eq.~\eqref{eq:main}.

\subsection{Large-box limit of the explicit weights}\label{sec:largebox}
We use the large-box profile to derive the prefactor limit
$\lim_{D\to\infty}\lim_{\ell\to\infty}p_\ell=\ee^{-1}$ of
Theorem~\ref{thm:box} and the strict bound $b_D^+<5(6/5)^D$ of
Theorem~\ref{thm:main} for every fixed $D\ge2$.
We first hold $D$ and $a=K/2>0$ fixed. As $\ell\to\infty$, the bond
profile on the unit interval tends to
\[
f_a(x)=1-\frac{\cosh(a(2x-1))}{\cosh a}.
\]
Write $I_1=\int_0^1 f_a$, $I_2=\int_0^1 f_a^2$, and
$J=\int_0^1(f_a')^2$. Integration gives
\begin{subequations}\label{eq:integrals}
\begin{gather}
I_1=1-\tanh(a)/a,\\
 I_2=1-\frac{3\tanh a}{2a}+\tfrac12\sech^2a,\\
 J=2a\tanh a-2a^2\sech^2a.
\end{gather}
\end{subequations}
The limit $\ell\log r\to-2a$ gives uniform convergence to $f_a$ on the
mesh, so the Riemann sums satisfy $(S/\ell,Q/\ell)\to(I_1,I_2)$.
The energy identity after Eq.~\eqref{eq:force} then gives
$\ell E\to 2a^2(I_1-I_2)=J/2$.

To track the roots, rescale the shift by writing $u=\ell z$.
Both polynomials $u\mapsto F_i(u/\ell)$ converge coefficientwise to
\begin{equation}
 (I_2-I_1^2)u^2-I_2J/4.                                     \label{eq:limitquad}
\end{equation}
Indeed $c_0=O(\ell^{-1})$, and the midpoint identity in
Eq.~\eqref{eq:midenergy} gives $W=O(\ell^{-2})$.
Equations~\eqref{eq:f1} and~\eqref{eq:f2} now give Eq.~\eqref{eq:limitquad}.
Since $I_2-I_1^2>0$ and $J>0$, the positive roots of the two rescaled
quadratics converge to the same positive number. Their minimum,
$\ell\beta$, has the same limit, so $\beta=O(\ell^{-1})$. Substituting
$u=\ell\beta$ in the first rescaled polynomial gives $F_1(\beta)\to0$ even when
$F_2$ sets the finite-box shift. Since
$Q_d/\ell\to I_2$, we obtain $\ell(P^2/Q_d-A)\to0$.

Taking the limit in Eqs.~\eqref{eq:ks} and~\eqref{eq:factor} gives
\begin{subequations}
\begin{gather}
 \lim_{\ell\to\infty}\ell^2t_\ell
 =\Phi_D(a):=\frac{J}{2I_2}\left(\frac{I_2}{I_1^2}\right)^D,
                                                                  \label{eq:phi}\\
 \lim_{\ell\to\infty}p_\ell=\left(\frac{I_1^2}{I_2}\right)^D. \label{eq:phip}
\end{gather}
\end{subequations}
The limiting quadratic also proves admissibility for all sufficiently
large boxes at each fixed $a$. We may therefore use any such profile
to bound $b_D^+$.

As $a\to\infty$, Eq.~\eqref{eq:integrals} gives a longitudinal energy cost
$J/(2I_2)=a+O(1)$ and a normalization factor $I_2/I_1^2=1+1/(2a)+O(a^{-2})$.
Since the latter appears once per coordinate in Eq.~\eqref{eq:phi}, a
correction of order $1/D$ to each factor survives in the product.
Taking $a_D=\kappa D/2$ with fixed $\kappa>0$ gives
$D\log(I_2/I_1^2)\to1/\kappa$, and hence
\[
 \lim_{D\to\infty}\frac{\Phi_D(a_D)}{D}
     =\frac{\kappa}{2}\ee^{1/\kappa}.
\]
This function has its unique minimum at $\kappa=1$. The choice
$2a=D+5$ has the same limiting slope and meets the estimates at
$\ell\ge4(D+5)$. The reciprocal transverse factor in
Eq.~\eqref{eq:phip} gives the iterated prefactor limit $\ee^{-1}$.

For $D=2$ and $3$ we evaluate the trial profiles directly.
Certified interval arithmetic applied to Eq.~\eqref{eq:integrals} gives
\begin{subequations}\label{eq:trials}
\begin{gather}
7.12130<\Phi_2(1.606)<7.12132,\\
 8.29272<\Phi_3(2.32)<8.29274.
\end{gather}
\end{subequations}
At $a=1.606$, the same calculation gives $I_2/I_1^2<6/5$.
Since $\Phi_2(1.606)<7.2$ and each increment in $D$ multiplies
$\Phi_D(1.606)$ by this ratio, $b_D^+<5(6/5)^D$ for every $D\ge2$.
This completes Theorem~\ref{thm:main}.

Figure~\ref{fig:boxes} compares the Helmholtz weights at the two trial
parameters of Eq.~\eqref{eq:trials} with the parabolic weights at nine
box lengths from $\ell=10$ to $128$.
At every sampled length the shifted Helmholtz weights give a lower
scaled threshold $\ell^2t_\ell$ [panels (a) and (b)] and a larger
prefactor $p_\ell$ [panels (c) and (d)]. Both relative changes are
larger in three dimensions. At $\ell=32$, for example, the threshold
falls by $2.35\%$ in two dimensions and $5.12\%$ in three, with
corresponding prefactor gains of $4.01\%$ and $10.77\%$.

\subsection{Finite-box tests on the square and cubic lattices}\label{sec:pvbs}
To test the two thresholds against the same local spectrum, we take the one-species
product vacua and boundary state (PVBS) model on the square and cubic lattices
\cite{bachmann2015product}. In the site basis $|0\rangle,|1\rangle$, each bond oriented
along a positive coordinate direction carries the projector
\begin{equation}\label{eq:pvbsbond}
 h=|11\rangle\langle11|+|\phi_\lambda\rangle\langle\phi_\lambda|,
 \qquad
 |\phi_\lambda\rangle=\frac{|01\rangle-\lambda|10\rangle}{\sqrt{1+\lambda^2}} .
\end{equation}
The product vacuum is a common zero-energy state. At $\lambda=1$ the
one-particle energy vanishes quadratically with momentum, so the bulk is
gapless (Appendix~\ref{app:pvbs}). Bachmann \emph{et al.}
proved a positive bulk gap for the couplings used here~\cite{bachmann2015product}.
Lemm and Nachtergaele used a Knabe criterion for multispecies PVBS models
in a perturbative regime~\cite{lemm2019gapped}. We first compare the two
thresholds on an $11\times11$ open square.

\begin{figure}[tb]
\centering
\includegraphics[width=\columnwidth]{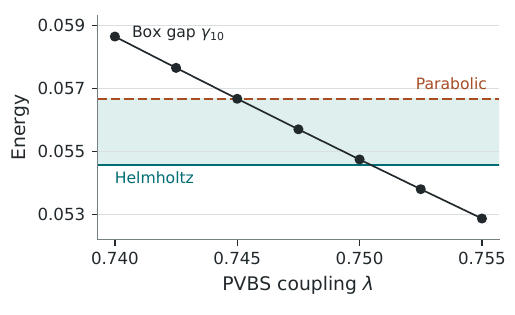}
\caption{Local gap of the square-lattice PVBS model at $\ell=10$.
Each dot is the midpoint of a certified spectral interval of width
at most $2\times10^{-8}$. The line joins sampled couplings. The shaded
band runs from the shifted Helmholtz threshold to the threshold for
the prescribed Lemm--Xiang weights of Eq.~\eqref{eq:lxweights}.}
\label{fig:pvbs}
\end{figure}

All boxes tested here lie below the cutoff $\ell\ge4(D+5)$ of
Theorem~\ref{thm:box}, so we check the overlap constraints by rational
interval arithmetic on the finite sums and apply Eq.~\eqref{eq:criterion}
directly (Appendix~\ref{app:formal}). At $\ell=10$ the sums give
$t_{10}<0.05456211$ and $p_{10}>0.88735$ for the shifted Helmholtz
weights with $a=1.606$. For the weights of Eq.~\eqref{eq:lxweights}
they give $t_{10}>0.05666402$.
Both thresholds are independent of $\lambda$, whereas the gap of the
fixed box crosses them in the interval $0.740\le\lambda\le0.755$ shown
in Fig.~\ref{fig:pvbs}.

\begin{figure*}[t]
\centering
\includegraphics[width=.99\textwidth]{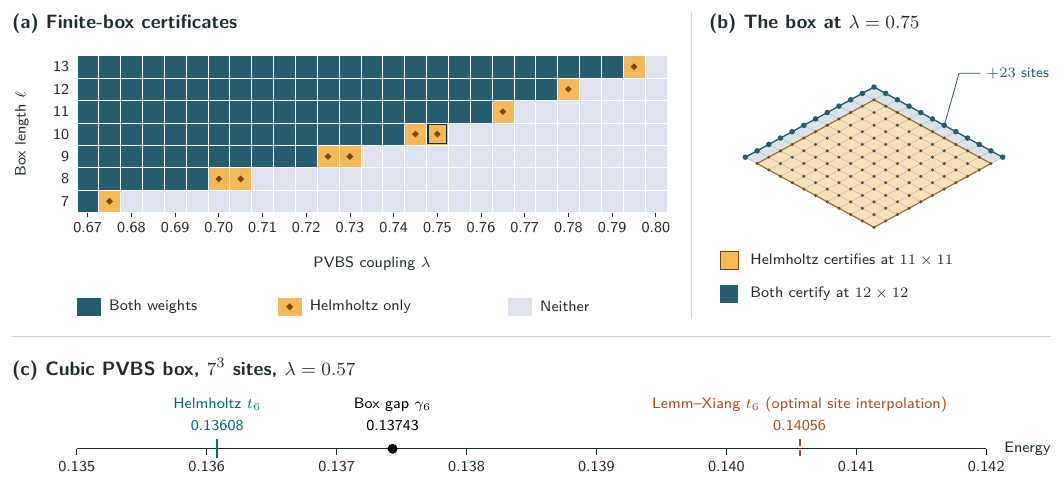}
\caption{Finite-box gap certificates for the PVBS model.
(a) On the square lattice each cell compares $\gamma_\ell$ with the
Helmholtz threshold and the prescribed Lemm--Xiang threshold of
Eq.~\eqref{eq:lxweights}. Both certify a gap in blue cells, only the
Helmholtz weights do so at the gold diamonds, and neither does so in
pale cells. All sampled couplings lie in the gapped bulk regime.
(b) At the outlined cell the Helmholtz weights suffice on $11\times11$
sites. The prescribed parabolic weights require the next square, with
23 more sites. (c) On the cube the dot marks the midpoint of the
certified interval $[0.13743112,0.13743113]$ for $\gamma_6$. The
parabolic threshold here uses the optimal site interpolation at fixed
Lemm--Xiang bond weights.}
\label{fig:pvbsmap}
\end{figure*}

The bond projector in Eq.~\eqref{eq:pvbsbond} conserves particle number,
and each sector with $m\ge2$ particles has energy at least $mE_2/2$,
where $E_2$ is the lowest two-particle energy (Appendix~\ref{app:pvbs}).
At $\lambda=3/4$, $E_2$ lies strictly between zero and the first positive
one-particle energy, so the bounds on $E_2$ apply to the full box gap,
\begin{equation}\label{eq:pvbsgap}
 0.05473796\le\gamma_{10}\le0.05473798 .
\end{equation}
Inserting the lower endpoint into Eq.~\eqref{eq:criterion} gives
$\gamma_L^{\rm per}>1.55\times10^{-4}$ for every $L>20$ with the
Helmholtz weights. The exact torus gap at this coupling is $2/25$
(Appendix~\ref{app:pvbs}). With the Lemm--Xiang bond weights fixed, the
minimum threshold over the admissible site interpolation parameters
exceeds $0.055428068$ (Appendix~\ref{app:formal}), above the upper bound
on the box gap in Eq.~\eqref{eq:pvbsgap}.

For the box-size comparison in Fig.~\ref{fig:pvbsmap}(a,b), we use $a=1.606$
for the Helmholtz weights and Eq.~\eqref{eq:lxweights} for the parabolic
weights. We test both prescriptions at seven consecutive
lengths over $0.67\le\lambda\le0.80$. At $\lambda=3/4$ the first certifying
length in this range is $\ell=10$ for the Helmholtz weights and $\ell=11$
for the prescribed parabolic weights. The corresponding local calculations
use 121 and 144 sites for the same torus with $L>22$.

On a $7^3$ cube at $\lambda=0.57$, the local gap lies above the
Helmholtz threshold for $a=2.32$ and below the minimum over the
Lemm--Xiang site interpolation at fixed bond weights
[Fig.~\ref{fig:pvbsmap}(c)]. With $p_6>0.97327$, the Helmholtz weights
certify $\gamma_L^{\rm per}>1.313\times10^{-3}$ for every $L>12$.

\section{Discussion}\label{sec:discussion}
The linear cost in $D$ is already present for product weights subject only
to the collinear overlap constraint, since this constraint links the
transverse mean to the longitudinal one. The weights that attain the
matching high-dimensional slope satisfy both constraints of the operator
criterion.

For a product trial function $u(x)=\prod_{j=1}^D f_a(x_j)$ on the unit
cube, the variational quotient for torsion reduces to
\begin{equation}
 \frac{\int |\nabla u|^2}{(\int u)^2}
   =\frac{D J I_2^{D-1}}{I_1^{2D}}=2D\,\Phi_D(a).             \label{eq:torsion}
\end{equation}
Kerr obtained the hyperbolic-cosine factors in this trial function for
rectangular torsion, with a square-section parameter near
$1.606114$~\cite{kerr1968extension}. In the spin criterion the bond and site arrays
have different lengths, and we use the transverse shift to enforce both
overlap constraints before taking the continuum limit.

At fixed $D$, the bounds leave open the convergence of $b_{D,\ell}$ and
the value of the infimum over all large-box profiles. One way to enlarge
the class of gap certificates is to vary the local operator decomposition.
For spin chains, Rai \emph{et al.} optimized over such decompositions in a
hierarchy of semidefinite programs that includes Knabe's bound~\cite{rai2026hierarchy}.
In our $D$-dimensional boxes, the product form enters the lower bound
through the factor $Y^{D-1}$ in Eq.~\eqref{eq:normalized}. Whether bond
weights that depend jointly on the coordinates can yield a threshold
$C/\ell^2$ with $C$ independent of $D$ remains open.

\section*{Data availability}
The public repository in Ref.~\cite{knabesoftware} contains
the Lean~4 proofs, the plotting scripts, the finite-box data
for Fig.~\ref{fig:boxes}, and the certified PVBS gap bounds for
Figs.~\ref{fig:pvbs} and~\ref{fig:pvbsmap}. Appendix~\ref{app:formal}
describes the scope of the formal proofs and the rational threshold bounds.

\section*{AI Use Disclosure}
This work was conducted through human–AI collaboration, with OpenAI GPT-6.2 and
Google Gemini 4 Neon tools assisting in the exploration of weight choices. The
authors carried out the theoretical analysis, mathematical derivations,
Lean formalization, and numerical verification, with additional AI
assistance in Lean proof development and plotting code. OpenAI Codex
(GPT-6.2) assisted with manuscript preparation.

\appendix
\section{From weighted boxes to the torus gap}\label{app:operator}
Let $w_t(e)$ be the product weight on $B_t$, extended by zero to the
remaining edges. Set $B_t^w=\sum_e w_t(e)h_e$,
$s=S_cS_d^{D-1}$, and $N=\ell n^{D-1}$. Each edge $e$ belongs to
$N$ boxes, and $\sum_t w_t(e)=s$ because the coordinate sums factor.

Write $y_t$ for the projection of $x$ onto $(\ker H_t)^\perp$.
Since every bond projection in the box annihilates $x-y_t$, we have
$\langle y_t,B_t^w x\rangle=\langle x,B_t^w x\rangle$. The local gap
bound gives $\gamma_\ell\|y_t\|^2\le\langle x,H_t x\rangle$. Expanding
the nonnegative square $\|B_t^w x-\gamma_\ell(s/N)y_t\|^2$ and summing
over $t$ gives
\begin{equation}
 \sum_t\|B_t^w x\|^2\ge
 \gamma_\ell\frac{s^2}{N}\langle x,Hx\rangle
 =\gamma_\ell K_4\langle x,Hx\rangle.                        \label{eq:localop}
\end{equation}

In the same sum of squares the coefficient of the ordered pair $(e,f)$
is $\sum_t w_t(e)w_t(f)$. It equals $K_0$ for $e=f$, $K_1$ for consecutive
collinear bonds, and $K_3$ for perpendicular bonds sharing a site.
For distinct parallel bonds a displacement along the bond axis costs at
least the first autocorrelation step of $c$. A transverse displacement
costs at least the first step of $d$. The corresponding coefficients are
therefore at most $\max(K_1,K_2)$. For perpendicular bonds the mixed
correlations are maximal when their centers are as close as the lattice
allows. This gives the upper bound $K_3$. To see these monotonicity
properties, write each sequence as a nonnegative sum of indicators of
nested centered intervals. It suffices to compare two such intervals,
whose common length on the line can only decrease as they move away from
the closest alignment. The bounds apply to the torus windows
for $2\ell<L$ by taking a displacement of smallest absolute value.

For disjoint edges $h_e h_f$ is itself a projection, so increasing its
coefficient to $K_3$ gives an upper bound. For a consecutive collinear
pair use
$2\operatorname{Re}\langle h_ex,h_fx\rangle\ge
-\|h_ex\|^2-\|h_fx\|^2$.
Each edge has two collinear neighbors. Summing the diagonal correction
$K_0-K_3$ and the collinear correction $2(K_3-K_1)$ gives
\begin{equation}\label{eq:globalop}
\begin{split}
 \sum_t\|B_t^w x\|^2 \le{}& K_3\|Hx\|^2\\
 &+(K_0+K_3-2K_1)\langle x,Hx\rangle.
\end{split}
\end{equation}
Take $Hx=\lambda x$ with $\lambda>0$ in
Eqs.~\eqref{eq:localop} and~\eqref{eq:globalop}, and divide by
$K_3\lambda\|x\|^2$ to obtain Eq.~\eqref{eq:criterion}.

\section{A discrete energy--variance estimate}\label{app:interp}
We derive Eq.~\eqref{eq:interp} for any real $c$ and $n=\ell+1\ge2$.
Place $v=(0,c_0,\ldots,c_{\ell-1})$ on a cycle of $n$ sites. Subtract
the mean $m_*=S_c/n$ and write
\begin{align*}
 V&=\sum_i(v_i-m_*)^2=Q_c-S_c^2/n,\\
 G&=\sum_i(v_{i+1}-v_i)^2=2E.
\end{align*}
Use linear interpolation between neighboring values of $v_i-m_*$ to
define a periodic function $F$ on $[0,n]$. Direct integration gives
$\int F=0$, $\int |F'|^2=G$, and $\int F^2=X_*=V-G/6$. Inequality
(1.3) of Ref.~\cite{ilyin2016one}, rescaled to period $n$, reads
\begin{equation}
 \|F\|_\infty^2\le \sqrt{G X_*}-2X_*/n.                    \label{eq:periodic}
\end{equation}
If $V=0$, all entries are zero. For $V>0$, the smallest nonzero
eigenvalue of the cycle Laplacian gives
$G/V\ge4\sin^2(\pi/n)\ge16/n^2$.
This bound makes $x\mapsto\sqrt{Gx}-2x/n$ increasing on $[0,V]$.
Since $F(0)=-m_*$ at the padded site and $X_*\le V$,
Eq.~\eqref{eq:periodic} yields $m_*^2+2V/n\le\sqrt{GV}$.
In particular $Q_c/n=m_*^2+V/n\le\sqrt{GV}$, which gives
Eq.~\eqref{eq:interp} on squaring.

\section{Finite-box moment estimates}\label{app:moments}
Throughout this appendix $K\ge7$ and $\ell\ge4K$. Let $x=K/\ell$,
$q=r^{\ell+1}$, and $g_j=1-c_j$. Set $u=S_g/\ell$ and $v=Q_g/\ell$.
Summing the two geometric tails gives
\begin{subequations}\label{eq:geoms}
\begin{gather}
u=\frac{2}{K}\frac{1-(1+x)q}{1+q},\\
 v=\frac{2r^2(1-r^{2\ell})/[\ell(1-r^2)]+2q}{(1+q)^2}.
\end{gather}
\end{subequations}
Since $r\le\exp[-K/(\ell+K)]$, we have
\begin{equation}
 q\le\ee^{-4K/5}\le 1/200,\qquad (2K^3+18K)q\le4.           \label{eq:tail}
\end{equation}
For the second inequality, $(2K^3+18K)\ee^{-4K/5}$ decreases for
$K\ge7$ and is less than $4$ at $7$. In Eq.~\eqref{eq:geoms},
$x\le1/4$ and $2r^2/[\ell(1-r^2)]=2/[K(2+x)]$. Hence
\begin{subequations}\label{eq:uv}
\begin{gather}
\frac{2}{K}(1-9q/4)\le u\le\frac{2}{K}, \\
 \frac{17}{20K}\le v\le\frac1K+2q.
\end{gather}
\end{subequations}
For the lower bound on $v$, retain the first term in its numerator and
use $r\ge4/5$, $r^\ell\le1/160$, and $2/(2+x)\ge8/9$.

Now $S=\ell(1-u)$ and $Q=\ell(1-2u+v)$. The ratio estimate in
Eq.~\eqref{eq:finscalar} is equivalent to
$v-u^2\le(1-u)^2/K$. Equation~\eqref{eq:uv} gives
\[
 v-u^2\le \frac1K-\frac4{K^2}
       +\left(2+\frac{18}{K^2}\right)q
 \le\frac1K(1-2/K)^2 .
\]
The last step uses Eq.~\eqref{eq:tail}. In the opposite direction
$v-u^2\ge17/(20K)-4/K^2\ge1/(4K)$. Since $0<c_j<1$ and
$S/\ell\ge1-2/K$, we obtain
\[
\ell/2\le Q\le\ell,\qquad \ell Q-S^2\ge\ell^2/(4K).
\]

The energy identity reads $2E=\mu\ell(u-v)$ with
$\mu=K^2/[\ell(\ell+K)]$. Equations~\eqref{eq:tail} and~\eqref{eq:uv}
give $u-v\ge1/(2K)$ (in particular $Kq\le1/20$).
Subtracting the two geometric sums gives
\[
\ell(u-v)=\frac{2r}{1-r^2}\frac{1-q}{1+q}
                 -\frac{2nq}{(1+q)^2}.
\]
Consequently $x/5\le E\le K/(2\ell+K)\le x/2$.

To compute the energy of $m$, extend the first differences of $c$ by zero
outside their support. The first differences of $m$ are adjacent averages
of this extended vector. For any finitely supported sequence $b$,
\[
 \sum_i b_i^2-\sum_i[(b_i+b_{i-1})/2]^2
       =\tfrac14\sum_i(b_i-b_{i-1})^2 .
\]
Each boundary contributes $c_0^2$, and Eq.~\eqref{eq:force} determines
the second differences in the interior. We obtain
\begin{equation}
 W=8[E-(M-A_m)]=2c_0^2+\mu^2 Q_g.                           \label{eq:midenergy}
\end{equation}
The formula $c_0=(1-r)(1-r^\ell)/(1+q)$ gives $c_0\le x$.
Also $\mu\le x^2$ and $Q_g\le2\ell/K$ by Eq.~\eqref{eq:uv}.
It follows that $0\le W\le(2+2x)x^2\le5x^2/2$.

\section{The active constraint and its excess}\label{app:excess}
We continue with $x=K/\ell\le1/4$. Both leading coefficients in
Eqs.~\eqref{eq:f1} and~\eqref{eq:f2} are at least $\ell^2/(4K)$.
For the first one use $nA-S^2=(\ell Q-S^2)+Q-nE$ together with
$Q\ge\ell/2$ and $E\le1/8$. The constant term of $F_1$ is negative.
For $F_2$ use $W\le 5x^2/2\le4E$. Both positive roots exist.
At $z=2x$ the quadratic term of $F_1$ is at least $K$.
The magnitudes of its linear and constant terms are each at most $K/4$,
since $S,M\le\ell$ and $E\le x/2$. This gives
\[
0<\beta\le 2x,\qquad P^2=\max(AQ_d,QA_d).
\]

When $P^2=AQ_d$ the excess vanishes. When $P^2=QA_d$, use
$Q_d-A_d=M-A_m+c_0\beta+\beta^2\ge E-W/8$. Thus
\begin{equation}
 P^2-AQ_d\le E(Q_d-Q)+QW/8.                                 \label{eq:excstep}
\end{equation}
From Eq.~\eqref{eq:shiftmom} and $\beta\le2x$ one gets
$Q_d-Q\le 4K+4nx^2\le21K/4$. Also
$Q_d\ge M=Q-E/2\ge3\ell/8$, so $Q_d-Q\le14xQ_d$.
Finally $Q\le2Q_d$ and $W\le16xE$. Dividing Eq.~\eqref{eq:excstep}
by $Q_d$ proves Eq.~\eqref{eq:excess}.

\section{Local spectrum of the PVBS box}\label{app:pvbs}
Since the Hamiltonian in Eq.~\eqref{eq:pvbsbond} conserves particle
number, we can work in each sector separately. Write $T$ for the
one-particle matrix on the open box and extend symmetric $m$-particle
wave functions by zero whenever two coordinates coincide. On this subspace $H_m$ is the compression
of $\sum_{j=1}^m T_j$, where $T_j$ acts on coordinate $j$.
Indeed each allowed hop has amplitude $-\lambda/(1+\lambda^2)$.
On a bond with two occupied sites the two one-particle diagonal
contributions add to one, exactly the energy of $|11\rangle$.

Let $E_2$ be the lowest two-particle energy. For $m\ge2$, fix the
coordinates of $m-2$ particles. The remaining wave function is a symmetric
two-particle vector that vanishes at coincidences, so the quadratic
form of $T_i+T_j$ on this slice is at least $E_2$ times its squared
norm. Summing over the fixed coordinates and then over all pairs counts
each $T_i$ exactly $m-1$ times, so $H_m\ge m E_2/2$. Where $E_2>0$, the full
open-box gap is the smaller of $E_2$ and the first positive eigenvalue
of $T$. The vacuum and the one-particle zero mode both have to be
excluded~\cite{bachmann2015product}.

In one coordinate let $(Bv)_j=(v_{j+1}-\lambda v_j)/\sqrt{1+\lambda^2}$,
$0\le j<\ell$. On the square or cube, $T$ is the sum of one copy of
$B^*B$ acting along each axis. Its first positive eigenvalue is thus
the smallest eigenvalue of $BB^*$.
The tridiagonal matrix $BB^*$ has diagonal one and off-diagonal
$-s$, where $s=\lambda/(1+\lambda^2)$. To compare the first positive
one-particle energy with a rational upper bound $u$ on $E_2$, we check
the leading principal minors of $BB^*-uI$. Their recurrence is
$d_0=1$, $d_1=1-u$, $d_k=(1-u)d_{k-1}-s^2d_{k-2}$.
Positivity of all $\ell$ minors puts the one-particle energy above $u$.

The two-particle basis consists of unordered pairs of distinct sites.
There are $\binom{121}{2}=7260$ pairs on the $11\times11$ square and
$\binom{343}{2}=58653$ on the $7^3$ cube. Each particle contributes
at most one per coordinate direction to the diagonal of $H_2$, so
$2D I-H_2$ is entrywise nonnegative. We use power iteration on this
matrix to find a test vector, then scale and round its entries to
positive integers. For the resulting $v$, the Perron bounds give
\begin{equation}\label{eq:pvbsinterval}
 \min_i\frac{(H_2v)_i}{v_i}
 \ \le E_2\le\
 \max_i\frac{(H_2v)_i}{v_i}.
\end{equation}
At rational $\lambda$ we evaluate every ratio with integers and round the
bounds outward. With the upper endpoint as $u$, the minor test succeeds
at every point in Figs.~\ref{fig:pvbs} and~\ref{fig:pvbsmap}, so the
two-particle interval encloses the full box gap. For every cell in
Fig.~\ref{fig:pvbsmap}(a), this interval lies strictly above or strictly
below the certified interval for each threshold. On the cube the same
test at $\lambda=57/100$ gives the interval in Fig.~\ref{fig:pvbsmap}(c).

On a periodic square the constant one-particle wave function has the
lowest energy $2(1-2s)$ by Fourier transformation. The compression
above gives $H_m\ge 2m(1-2s)$. At $\lambda=3/4$ the one-particle
state therefore attains the full torus gap $2/25$.
At $\lambda=1$ the same branch has dispersion $2-\cos k_x-\cos k_y$,
an example of the quadratic dispersion studied by Masaoka, Soejima, and
Watanabe~\cite{masaoka2024quadratic}.

\section{Formal proofs and finite-box certificates}\label{app:formal}
We prove Theorems~\ref{thm:main} and~\ref{thm:box} in Lean~4, including
the iterated limits of the threshold and prefactor. The operator proof
applies Eq.~\eqref{eq:criterion} to Hermitian projections on a finite-dimensional
complex Hilbert space by restriction of scalars to $\mathbb R$.
In Lean we derive Eq.~\eqref{eq:interp} using the discrete Dirichlet
Laplacian and bound the exponentials in Eq.~\eqref{eq:trials} by dyadic
intervals to certify the low-dimensional constants. The proofs pass kernel
replay, and an audit of all project declarations finds only propositional
extensionality, classical choice, and quotient soundness.

We use the parabolic profiles of Ref.~\cite{lemm2022quantitatively} in Fig.~\ref{fig:boxes}.
With $\eta_\ell=2(\sqrt{2}-1)/\ell$, the weights are
\begin{equation}\label{eq:lxweights}
\begin{aligned}
 c_j^{\rm LX}&=\ell+(\ell-1)j-j^2,\\
 d_i^{\rm LX}&=(1-\eta_\ell)(\ell+1+\ell i-i^2)
                  +\eta_\ell(\ell+2)^2/4 .
\end{aligned}
\end{equation}
Here $0\le j<\ell$ and $0\le i\le\ell$.

For the PVBS boxes in Sec.~\ref{sec:pvbs}, a separate Python calculation
brackets the Helmholtz shift $\beta$ by testing the signs of both quadratics,
Eqs.~\eqref{eq:f1} and~\eqref{eq:f2}, at rational endpoints.
For Eq.~\eqref{eq:lxweights} we enclose $\sqrt{2}$ by integer squaring.
The Helmholtz shift adds the same constant to each site weight, and the
coefficient of $\eta_\ell$ in $d_i^{\rm LX}$ is $(i-\ell/2)^2$.
Each $K_i$ is therefore nondecreasing in the respective parameter.
The endpoint sums bound $t_\ell$ and $p_\ell$ in Eq.~\eqref{eq:threshold}.
For the parabolic weights we also check that the lower bound on $K_3$
is at least the upper bounds on $K_1$ and $K_2$. Appendix~\ref{app:pvbs}
encloses the box gap independently by integer evaluation of
Eq.~\eqref{eq:pvbsinterval} and a principal-minor test.
A box certifies a positive torus gap when its lower gap bound exceeds
the upper threshold bound.

At $D=2$ and $\ell=10$ we can minimize the parabolic threshold over the
interpolation parameter, as suggested for small boxes in Remark~2.3(ii)
of Ref.~\cite{lemm2022quantitatively}. Keep $c_j=10+j(9-j)$ in Eq.~\eqref{eq:lxweights} and
replace $\eta_\ell$ by $x\in[0,1]$. Then $d_i=11+i(10-i)+x(i-5)^2$.
The weights are positive, symmetric, and unimodal throughout this interval.
Substitution into Eq.~\eqref{eq:threshold} gives
\begin{equation}\label{eq:parabolictrial}
 t_{10}(x)=\frac{3(1651-1430x-5405x^2)}{440(13+5x)^2}.
\end{equation}
Its derivative has the sign of $-(5+19x)$, so the largest admissible
$x$ minimizes the threshold. The two overlap differences are
\[
\begin{aligned}
 (K_3-K_1)/484  &=1183-6110x-17105x^2,\\
 (K_3-K_2)/1980 &=143-1342x-2257x^2 .
\end{aligned}
\]
Both decrease on $[0,1]$. The first is positive at $x=1/10$, and the
second changes sign between $0.09224618$ and $0.09224619$. Its zero
$x_*$ is therefore the largest admissible parameter. Evaluating
Eq.~\eqref{eq:parabolictrial} at the two bracketing values gives
\[
 0.055428068<t_{10}(x_*)<0.055428070 .
\]

On the $7^3$ cube ($D=3$, $\ell=6$), keep the bond weights in
Eq.~\eqref{eq:lxweights} and again vary $x\in[0,1]$. The overlap
constraints reduce to $101x^2+54x\le27$ and $225x^2+350x\le63$.
The second binds first, at $x_*=(16\sqrt7-35)/45$. Differentiating
Eq.~\eqref{eq:threshold} gives
\[
 t'_6(x)=-\frac{9(117x^3+193x^2+447x+267)}{56(x+3)^5}<0 .
\]
Table~2 of Ref.~\cite{lemm2022quantitatively} gives the minimum as $0.141$ to three
decimal places. Evaluating $t_6$ at the rational endpoints
$0.16293379948<x_*<0.16293379950$ gives
\[
  0.1405636489<t_6(x_*)<0.1405636491 .
\]
For the Helmholtz weights at $a=2.32$ we obtain $t_6<0.136081212$
and $p_6>0.97327$.

\par
\interlinepenalty=10000
\bibliography{ref}
\end{document}